\documentclass[aps,prl,reprint,amsmath,amssymb,superscriptaddress]{revtex4-2}
\usepackage{graphicx}
\usepackage{mathtools}
\usepackage{bm,bbm}
\usepackage{orcidlink}
\usepackage{amsthm}
\usepackage{hyperref}
\hypersetup{colorlinks=true,citecolor=blue,urlcolor=blue,linkcolor=blue}
\usepackage{cleveref}
\crefname{equation}{Eq.}{Eqs.}
\Crefname{equation}{Equation}{Equations}
\crefname{figure}{Fig.}{Figs.}
\Crefname{figure}{Figure}{Figures}
\crefname{lemma}{Lemma}{Lemmas}
\Crefname{lemma}{Lemma}{Lemmas}
\newcommand{\tr}{\operatorname{Tr}}
\newcommand{\dd}{\,\mathrm{d}}
\newcommand{\dbar}{\,{\mathchar'26\mkern-12mu\mathrm{d}}}
\newcommand{\Id}{\mathbbm{1}}
\newcommand{\Afrm}{\mathrm A}
\newcommand{\Bfrm}{\mathrm B}
\newcommand{\Cfrm}{\mathrm C}
\theoremstyle{plain}
\newtheorem{axiom}{Axiom}
\newtheorem{lemma}{Lemma}

\begin{document}

\title{Relating Work Definitions in Quantum Thermodynamics}
\author{Frank Ernesto Quintela Rodr\'iguez\,\orcidlink{0000-0002-9475-2267}}
\affiliation{Condensed Matter Physics Center (IFIMAC), Universidad Aut\'onoma de Madrid, E-28049 Madrid, Spain}
\affiliation{Departamento de F\'isica Te\'orica de la Materia Condensada, Universidad Aut\'onoma de Madrid, E-28049 Madrid, Spain}
\date{\today}

\begin{abstract}
While the energy of a quantum system is well defined, its split into work and heat depends on the theoretical framework and is constrained mainly by consistency with the laws of thermodynamics. We examine three widely used definitions of work, derive exact relations among them, and discuss where their underlying views of thermodynamics agree and where they differ. For two coupled qubits, we show that the definitions can even disagree on whether the system performs work or has work done on it.
\end{abstract}
\maketitle

Early paradigms of quantum thermodynamics identify \textit{work} with the energy a system exchanges with a classical drive and \textit{heat} with the energy it exchanges with a reservoir, whose effect on the system is described by a master equation.
The corresponding split, which attributes work to changes of the Hamiltonian and heat to changes of the state, is consistent with the second law for weakly coupled open systems~\cite{Alicki} and is nowadays widely used in far more general settings~\cite{Binder}. 
In quantum devices, however, the systems involved often have no predetermined thermodynamic role, and the same system can act both as a driving field and as a source of noise~\cite{Campbell}. 
When the system becomes correlated with an environment that is finite, athermal, or strongly coupled, the first law is still expected to hold, but it no longer singles out a unique split into work and heat, and inequivalent definitions of work have been proposed.

We consider three of them, based on different principles. 
The first is the extension to arbitrary quantum dynamics of the split of the early paradigms, which attributes work to changes of the Hamiltonian and heat to changes of the state, so that work requires an explicit time dependence of the system Hamiltonian and any energy exchanged through the system-environment interaction $H_{SE}$ counts as heat (framework A)~\cite{Alicki,Binder}. The second is entropy based and counts changes in the eigenvalues of the state as heat and the dynamics of its eigenbasis as work (framework B)~\cite{Chenu}. The third derives thermodynamics from information conservation and identifies heat with the change in the bound energy of the environment, fixed by its intrinsic temperature (framework C)~\cite{Bera}. Each framework is internally consistent and satisfies the first law by construction, yet they can assign different work to the same process, reflecting contrasting views on whether part of the energy exchanged through $H_{SE}$ should count as work rather than heat~\cite{Ahmadi}. 
Without explicit relations among these definitions, it remains unclear when they agree, how much they differ, and whether statements about work extraction from quantum systems depend on the definition adopted.

In this Letter, we derive exact relations among the three work assignments for a system that evolves unitarily together with its environment, and express all of them through the interaction $H_{SE}$ between the partitions.
We first recast the known relation between frameworks A and B, which differ by the energy change generated by the dynamics of the eigenbasis of the system state, and write this term through the interaction Hamiltonian $H_{SE}$ for arbitrary interactions and correlations, generalizing Ref.~\cite{Chenu}.
This shows that the energy change counted as work by framework B and as heat by framework A is produced entirely by $H_{SE}$, where for weakly coupled (uncorrelated) system-environment states it reduces to the action of a mean-field drive, while for correlated states the distinction is less clear-cut. We then show that the work of framework C differs from that of framework A by the expectation value of a single commutator of $H_{SE}$ with an operator that combines the system Hamiltonian with the effective Hamiltonian $-T_E\ln\rho_E$ of the environment.
The same structure fixes the difference between frameworks C and B, with $H_{SE}$ shifted by the generator of the eigenbasis dynamics relating frameworks A and B. 
Finally, we illustrate our results for two qubits with an antiferromagnetic XY coupling~\cite{Hewgill}, for which the definitions disagree in sign over finite time intervals, so that whether the system performs or receives work depends on the framework adopted.

Let us consider a system $S$ coupled to an environment $E$, with joint state $\rho_{SE}$ and Hamiltonian
\begin{align}
&H_{\rm tot}(t)\coloneqq H_S(t)\otimes\Id_E+\Id_S\otimes H_E+H_{SE}(t),
\label{eq:htot}
\end{align}
where $H_E$ is fixed, so that no external control acts on the environment. The joint state evolves unitarily according to the von Neumann equation $\dot\rho_{SE}=-i[H_{\rm tot},\rho_{SE}]$, and the reduced state dynamics is given by 
\begin{align} \label{eq:red_dynamics}
    &\dd\rho_S=-i[H_S,\rho_S]\dd t-i\tr_E[H_{SE},\rho_{SE}]\dd t,
\end{align}
where the term in $H_E$ has vanished under $\tr_E$.
We set $\hbar=k_B=1$ and denote the von Neumann entropy by $S(\rho)\coloneqq-\tr[\rho\ln\rho]$.
The reduced states are given by $\rho_S\coloneqq\tr_E\rho_{SE}$ and $\rho_E\coloneqq\tr_S\rho_{SE}$, with local energies $E_S\coloneqq\tr_S[H_S\rho_S]$ and $E_E\coloneqq\tr_E[H_E\rho_E]$. 
By convention, work done on $S$ and heat absorbed by $S$ or $E$ are counted as positive.
All three frameworks share the following energy balance.
\begin{axiom}[First law]
\label{axiom_1}
The energy differential of a system $S$ decomposes as
\begin{align}
&\dd E_S=\delta W+\delta Q,
\label{eq:first-law-axiom}
\end{align}
where $\delta W$ is the work done on $S$ and $\delta Q$ is the heat supplied to $S$ by its surroundings.
\end{axiom}
\noindent While \Cref{axiom_1} fixes only the energy balance of $S$, each framework specifies $\delta W$ and $\delta Q$ through its own definitions of work and heat.
In framework A, work and heat are the energy changes due to variations of the Hamiltonian and of the state, respectively. 
For $S$, \Cref{axiom_1} then holds with
\begin{subequations}\label{eq:A-first-law}
\begin{align}
&\dd E_S=\delta W_S^{\Afrm}+\delta Q_S^{\Afrm},\\
&\delta W_S^{\Afrm}\coloneqq\tr_S[\rho_S\,\dd H_S],\quad \delta Q_S^{\Afrm}\coloneqq\tr_S[H_S\,\dd\rho_S].
\end{align}
\end{subequations}
Since $\tr_S[H_S[H_S,\rho_S]]=0$ in \cref{eq:red_dynamics} by cyclicity of the trace, the local commutator term does not contribute to $\delta Q_S^{\Afrm}$. 
Therefore, heat in framework A only captures the part of $\dd\rho_S$ generated by the coupling to $E$,
\begin{align}
&\delta Q_S^{\Afrm}=-i\,\dd t\,\langle[H_S\otimes\Id_E,H_{SE}]\rangle_{SE},
\label{eq:A-heat-interaction}
\end{align}
where $\langle X\rangle_{SE}\coloneqq\tr_{SE}[\rho_{SE}X]$ and we have used the cyclicity of the trace.
Thus, a purely local unitary evolution exchanges no heat~\cite{Binder}.

In framework B, changes in the eigenvalues of $\rho_S$ are attributed to heat, while the dynamics of its eigenprojectors are associated to work~\cite{Chenu}, because moving the eigenprojectors changes the energy without changing the entropy, $S(\rho_S)=-\sum_kr_k\ln r_k$, and an energy change at constant entropy is identified with work.
For a differentiable spectral resolution $\rho_S=\sum_k r_k P_k$, with $P_k\coloneqq|r_k\rangle\langle r_k|$, the state differential splits as
\begin{align}
&\dd\rho_S=\sum_k\dd r_kP_k+\sum_kr_k\dd P_k\eqqcolon\dbar\rho_S^{(\mathrm{ev})}+\dbar\rho_S^{(\mathrm{ep})},
\label{eq:spectral-split}
\end{align}
where $\dbar$ denotes an inexact differential.
The corresponding heat and work differentials are
\begin{subequations}
\label{eq:B-defs}
\begin{align}
&\dbar Q_S^{\Bfrm}\coloneqq\tr_S[H_S\dbar\rho_S^{(\mathrm{ev})}],\\
&\dbar W_S^{\Bfrm}\coloneqq\tr_S\!\left[\rho_S\dd H_S+H_S\dbar\rho_S^{(\mathrm{ep})}\right],
\end{align}
\end{subequations}
which by construction sum to $\dd E_S$, so that \Cref{axiom_1} holds with $\delta W=\dbar W_S^{\Bfrm}$ and $\delta Q=\dbar Q_S^{\Bfrm}$.
Since $\dd P_k=|\dd r_k\rangle\langle r_k|+|r_k\rangle\langle\dd r_k|$, the dynamics of the projectors is given by $\dd P_k=-i[\dd G_S,P_k]$, with the generator $\dd G_S=i\sum_j(|\dd r_j\rangle\langle r_j|-\langle r_j|\dd r_j\rangle P_j)+\dd O_S$ and $[\dd O_S,P_k]=0$ for all $k$. 
The eigenprojector part of $\dd\rho_S$ then evolves as
\begin{subequations}\label{eq:ep-evolution}
\begin{align}
&\dbar\rho_S^{(\mathrm{ep})}=-i[\dd G_S,\rho_S],\label{eq:ep-evolution-a}\\
&\dd G_S=(H_S+V_S)\dd t,\label{eq:ep-generator}\\
&V_S\coloneqq\sum_{j\neq k}\frac{P_j\tr_E[H_{SE},\rho_{SE}]P_k}{r_k-r_j},
\end{align}
\end{subequations}
where \cref{eq:ep-generator} is exact up to an operator $\dd O_S$ such that ${[\dd O_S,P_k]=0}$ for all ${k}$, while the eigenvalue part is $\dbar\rho_S^{(\mathrm{ev})}=-i\,\dd t\sum_kP_k\tr_E[H_{SE},\rho_{SE}]P_k$. 
Together they reproduce the reduced dynamics, \cref{eq:red_dynamics}, and both are derived in the End Matter.
\Cref{eq:ep-evolution} does not provide a closed evolution for $\rho_S$, since $\tr_E[H_{SE},\rho_{SE}]$ involves the full state $\rho_{SE}$. This follows from making no approximation on $H_{SE}$, and the evolution closes only when $\tr_E[H_{SE},\rho_{SE}]$ can be expressed through $\rho_S$, as in the uncorrelated case discussed below.
Inserting \cref{eq:ep-evolution} into \cref{eq:B-defs} gives
\begin{subequations}\label{eq:AB-relation}
\begin{align}
&\dbar W_S^{\Bfrm}=\delta W_S^{\Afrm}+\dbar W_{\mathrm{cd},S},\\
&\dbar Q_S^{\Bfrm}=\delta Q_S^{\Afrm}-\dbar W_{\mathrm{cd},S},
\end{align}
\end{subequations}
where $\dbar W_{\mathrm{cd},S}\coloneqq\tr_S[H_S\dbar\rho_S^{(\mathrm{ep})}]=-i\tr_S\!\left[\rho_S[H_S,V_S]\right] \dd t$ is the work associated with the eigenprojector dynamics. Since the $H_S$ part of the generator contributes $\tr_S[\rho_S[H_S,H_S]]=0$, this work is generated entirely by $H_{SE}$ and depends on the environment through $\tr_E[H_{SE},\rho_{SE}]$, which enters $V_S$.

Frameworks A and B therefore differ only in how they classify $\dbar W_{\mathrm{cd},S}$. To interpret this term, we write $\rho_{SE}=\rho_S\otimes\rho_E+\chi_{SE}$ and $H_{SE}=\sum_aA_a\otimes B_a$, so that the interaction term splits exactly into a mean-field part and a correlation part, $\tr_E[H_{SE},\rho_{SE}]=[H_{\mathrm{mf}},\rho_S]+\tr_E[H_{SE},\chi_{SE}]$, with $H_{\mathrm{mf}}\coloneqq\tr_E[H_{SE}(\Id_S\otimes\rho_E)]=\sum_a\langle B_a\rangle_{\rho_E}A_a$. The mean-field part acts on $S$ as an external field of strengths $\langle B_a\rangle_{\rho_E}$ and only rotates the eigenbasis of $\rho_S$, whereas the eigenvalues change as $\dd r_k=-i\,\dd t\,\langle r_k|\tr_E[H_{SE},\chi_{SE}]|r_k\rangle$. When $S$ and $E$ remain uncorrelated, as to leading order in a weak coupling, $\chi_{SE}$ can be neglected and all $\dd r_k$ vanish. The entropy of $S$ is then unchanged and $\dbar W_{\mathrm{cd},S}$ is generated by the mean field alone, which supports framework B in counting it as work. Even in this case, however, the field is set by the environment rather than by an external agent. If only $H_S$ is accessible to a controller, no operational control is available over this energy change, which supports framework A in counting it as heat. The two frameworks thus disagree already in this simplest setting. When $\tr_E[H_{SE},\chi_{SE}]$ does not vanish, the entropy of $S$ changes and the eigenbasis rotates while the spectrum changes, so the mean-field argument for counting $\dbar W_{\mathrm{cd},S}$ as work no longer applies.

A different route to the first law is provided by framework C, in which thermodynamics emerges as a consequence of information conservation, that is, of transformations that preserve the global von Neumann entropy~\cite{Bera}. System and environment are treated on an equal footing, without a reference temperature, and the environment may be finite, athermal, and correlated with the system.
The central quantity is the intrinsic temperature, defined for any state $\rho$ of a system with Hamiltonian $H$. Among all states with the same entropy as $\rho$, the one with minimal energy is the completely passive state $\gamma\coloneqq e^{-\beta H}/Z$, with $S(\gamma)=S(\rho)$. Its inverse temperature $\beta$ labels the entropy class of $\rho$ and defines the intrinsic temperature $T\coloneqq\beta^{-1}$. The energy of $\gamma$, $B(\rho)\coloneqq\tr[H\gamma]$, is the bound energy, the part of the energy of $\rho$ that cannot be extracted as work by entropy-preserving operations, and the remainder, $F(\rho)\coloneqq\tr[H\rho]-B(\rho)$, is the free energy. 
Applied to the environment, these define $\gamma_E$, $T_E$, $B_E(\rho_E)$, and $F_E^{\Cfrm}(\rho_E)=E_E-B_E(\rho_E)$, where the superscript ${\Cfrm}$ indicates the framework under consideration.
For an entropy-preserving transformation $\rho_{SE}\to\rho'_{SE}$, the work cost of implementing it is $W\coloneqq\Delta E_S+\Delta E_E$~\cite{Bera}, and the work assigned to $S$ is $\Delta W_S^{\Cfrm}\coloneqq W-\Delta F_E^{\Cfrm}$, with $\Delta F_E^{\Cfrm}\coloneqq F_E^{\Cfrm}(\rho'_E)-F_E^{\Cfrm}(\rho_E)$. In differential form,
\begin{align}
&\dd W_S^{\Cfrm}=\dd E_S+\dd E_E-\dd F_E^{\Cfrm}.
\label{eq:C-work}
\end{align}

For heat, framework C departs from standard thermodynamics, where the bath starts in a thermal state uncorrelated with the system and the heat dissipated is the change $\Delta E_E$ of its internal energy or, in information-theoretic treatments, $T\Delta S_E$, with $T$ the bath temperature~\cite{BeraNC}. 
For an arbitrary, possibly athermal environment, framework C identifies the heat dissipated by $S$ with the change in the bound energy of $E$, $\Delta Q_E^{\Cfrm}\coloneqq B_E(\rho'_E)-B_E(\rho_E)$. Since $B_E$ is the energy of the completely passive state with entropy $S_E$, this heat equals $\Delta Q_E^{\Cfrm}=\int_{S_E}^{S'_E}(\mathrm{d}B_E/\mathrm{d}s)\dd s=\int_{S_E}^{S'_E}T(s)\dd s$, where $T(s)$ is the intrinsic temperature at entropy $s$. It therefore differs from $\Delta E_E$ in general and reduces to $T_E\Delta S_E$ only for small entropy changes~\cite{Bera}. 
Below we will use its differential form $\dd Q_E^{\Cfrm}\coloneqq\dd B_E=T_E\dd S_E$.
Since $F_E^{\Cfrm}=E_E-B_E$, \cref{eq:C-work} is the exact differential $\dd W_S^{\Cfrm}=\dd[E_S+B_E(\rho_E)]$, and with this definition of heat the energy of $S$ changes as
\begin{align}
&\dd E_S=\dd W_S^{\Cfrm}-\dd Q_E^{\Cfrm},
\label{eq:C-first-law}
\end{align}
which is \Cref{axiom_1} with $\delta W=\dd W_S^{\Cfrm}$ and $\delta Q=-\dd Q_E^{\Cfrm}$, so that the heat supplied to $S$ is minus the heat dissipated into $E$.
Equating the first law balances in \cref{eq:A-first-law,eq:C-first-law} and using the definition of ${\dd Q_E^{\Cfrm}}$ above, we obtain
\begin{align}
&\dd W_S^{\Cfrm}=\delta W_S^{\Afrm}+\delta Q_S^{\Afrm}+T_E\dd S_E.
\label{eq:work-comparison}
\end{align}
The two work assignments thus differ by the sum of the heat flowing into $S$ in framework A and the change in the environment's bound energy in framework C.
To relate these frameworks, we define $K_{SE}\coloneqq H_S\otimes\Id_E-T_E\Id_S\otimes\ln\rho_E$. Our main result is the following.
\begin{lemma}{}
\label{lem:CA-work}
For a full-rank $\rho_E$ with finite intrinsic temperature, $\beta_E>0$, the unitary bipartite dynamics generated by \cref{eq:htot} gives
\begin{align}
&\dd W_S^{\Cfrm}=\delta W_S^{\Afrm}-i\,\dd t\,\langle[K_{SE},H_{SE}]\rangle_{SE}.
\label{eq:proposition1}
\end{align}
\end{lemma}

Each term of $K_{SE}$ generates one of the two contributions in \cref{eq:work-comparison}. The term $H_S$ gives the heat $\delta Q_S^{\Afrm}$ flowing into $S$ in framework A, and $-T_E\ln\rho_E$, the entropy operator of the environment weighted by its intrinsic temperature, gives the change $T_E\dd S_E=\dd B_E$ in its bound energy. The proof is given in the End Matter.
Since $\dd E_S+\dd E_E=\delta W_S^{\Afrm}-\dd\langle H_{SE}\rangle_{H_0}$, with $\dd\langle H_{SE}\rangle_{H_0}\coloneqq i\,\dd t\,\langle[H_0,H_{SE}]\rangle_{SE}$ the change of the interaction energy following an evolution under $H_0\coloneqq H_S\otimes\Id_E+\Id_S\otimes H_E$, \cref{eq:C-work} can also be written as $\dd W_S^{\Cfrm}=\delta W_S^{\Afrm}-\dd\langle H_{SE}\rangle_{H_0}-\dd F_E^{\Cfrm}$. 
Whenever $\dd F_E^{\Cfrm}=0$, that is, when $\rho_E$ is a Gibbs state of $H_E$ or when $\dd\rho_E$ is orthogonal to $\ln\rho_E-\ln\gamma_E$ (see End Matter), the work that framework C assigns to $S$ equals the rate of the work cost.
Combining $\delta W_S^{\Afrm}=\dbar W_S^{\Bfrm}-\dbar W_{\mathrm{cd},S}$ from \cref{eq:AB-relation} with \cref{lem:CA-work}  gives the corresponding relation between frameworks B and C,
\begin{align}
&\dd W_S^{\Cfrm}=\dbar W_S^{\Bfrm}-i\,\langle[K_{SE},H_{SE}\dd t-\dd G_S\otimes\Id_E]\rangle_{SE},
\label{eq:CB-relation}
\end{align}
where we have used $\tr_S[\rho_S[H_S,\dd G_S]]=\langle[K_{SE},\dd G_S\otimes\Id_E]\rangle_{SE}$.

The assumption of a fixed $H_E$ can be relaxed. With a time-dependent $H_E$, $H_{\rm tot}(t)$ can generate any joint unitary, so that, for an initially uncorrelated state $\rho_S\otimes\rho_E$, the reduced dynamics realizes any quantum channel on $S$ through its Stinespring dilation~\cite{NielsenChuang}. The relations between frameworks A and B are unaffected, since they involve only $H_S$ and the reduced dynamics of $S$. In framework C, with $\gamma_E$ and $T_E$ defined by the instantaneous $H_E$, the bound energy also changes at constant entropy, $\dd B_E=T_E\dd S_E+\tr_E[\gamma_E\dd H_E]$, and \cref{eq:proposition1} becomes
\begin{align}
&\dd W_S^{\Cfrm}=\delta W_S^{\Afrm}-i\,\dd t\,\langle[K_{SE},H_{SE}]\rangle_{SE}+\tr_E[\gamma_E\dd H_E],
\label{eq:proposition1-HE}
\end{align}
as shown in the End Matter. The extra term is the work done by the drive on the completely passive state of $E$, and it vanishes whenever the spectrum of $H_E$ does not change (i.e., under eigenprojectors rotations), in which case \cref{lem:CA-work} holds as stated.
Alternatively, the heat dissipated into $E$ can be identified with $T_E\dd S_E$, the information flowing into the environment, rather than with $\dd B_E$. The work assigned to $S$ then becomes
\begin{align}
&\dd W_S^{\Cfrm}=\dd E_S+T_E\dd S_E=\dd[E_S+B_E]-\tr_E[\gamma_E\dd H_E],
\label{eq:C-work-info}
\end{align}
and \cref{lem:CA-work} holds without the extra term for any $H_E(t)$. Since the last term in \cref{eq:C-work-info} is not the differential of a function of the state, the work then depends on the whole trajectory rather than only on the change of $E_S+B_E$. 

\begin{figure}[t]
\includegraphics[width=\columnwidth]{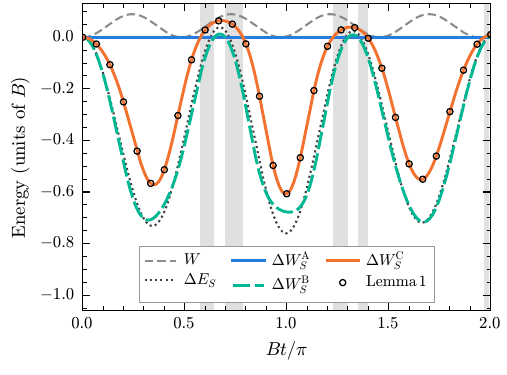}
    \caption{Work assigned to qubit $S$ by frameworks A, B, and C for the XY model of \cref{eq:xy}, compared with the work cost $W$ and the energy change $\Delta E_S$. Open circles show the time integral of the right-hand side of \cref{eq:proposition1}, which coincides with $\Delta W_S^{\Cfrm}$ since ${\delta W_S^{\Afrm}}=0$.
    In the shaded intervals, frameworks B and C assign work of opposite sign to $S$, $\Delta W_S^{\Cfrm}>0>\Delta W_S^{\Bfrm}$. 
The model parameters are $J_x=B$, $J_y=B/2$, and $r_0=0.8$, and the environment starts in a Gibbs state with $\beta B=1$. Energies are given in units of $B$.}
\label{fig:works}
\end{figure}

To illustrate these results, we consider two qubits without dissipation~\cite{Hewgill}, 
\begin{subequations}
\label{eq:xy}
\begin{align}
&H_S=B\sigma_z,\quad H_E=B\tau_z,\\
&H_{SE}=J_x\sigma_x\otimes\tau_x+J_y\sigma_y\otimes\tau_y,
\end{align}
\end{subequations}
where $\bm\sigma$ and $\bm\tau$ are the Pauli operators of $S$ and $E$, $B$ is the magnetic field, and $J_x,J_y>0$ are the strengths of the antiferromagnetic XY couplings. The local Hamiltonians are time independent, so energy is exchanged only through $H_{SE}$. For $J_x\neq J_y$, $H_{SE}$ also creates and annihilates excitations in pairs, so it does not conserve $H_S+H_E$ and the work cost $W$ is nonzero. 
We take the environment initially in a Gibbs state $\rho_E(0)=e^{-\beta H_E}/Z$ and the system in the state $\rho_S(0)=(\Id_S+r_0\sigma_x)/2$, which has coherence in the eigenbasis of $H_S$.
For qubits, it results that all three work assignments of frameworks A,B and C are functions of the Bloch vectors $\bm r_S$ and $\bm r_E$ of the reduced states.
With $\bm r_S=|\bm r_S|(\sin\theta\cos\phi,\sin\theta\sin\phi,\cos\theta)$, the energy of the system is $E_S=B|\bm r_S|\cos\theta$, and the bound energy of the environment is $B_E=-B|\bm r_E|$ (see End Matter), so that
\begin{subequations}\label{eq:qubit-works}
\begin{align}
&\dbar W_S^{\Bfrm}=B|\bm r_S|\,\dd\cos\theta,\quad \dbar Q_S^{\Bfrm}=B\cos\theta\,\dd|\bm r_S|,\label{eq:qubit-B}\\
&\dd W_S^{\Cfrm}=\dd E_S-B\,\dd|\bm r_E|,\label{eq:qubit-C}
\end{align}
\end{subequations}
together with $\delta W_S^{\Afrm}=0$ and the intrinsic temperature $T_E=B/\operatorname{artanh}|\bm r_E|$. 

\Cref{fig:works} shows that, for this model, the three definitions differ in magnitude and even in sign. Here $\Delta$ denotes changes accumulated from $t=0$, obtained by integrating the differentials in \cref{eq:qubit-works} along the trajectory. Since $H_S$ is time independent, framework A assigns no work to $S$ and counts its entire energy change as heat. 
In framework B, work comes from the rotation of $\bm r_S$ and heat from the change in its length, as indicated by \cref{eq:qubit-B}. 
Because $|\bm r_S|$ changes only moderately, this heat is small and $\Delta W_S^{\Bfrm}$ remains close to $\Delta E_S$. In framework C, the correlations with $S$ keep the entropy of $E$ above its initial value, so the heat $\Delta Q_E^{\Cfrm}=\Delta B_E$ dissipated into $E$ is positive and $\Delta W_S^{\Cfrm}=\Delta E_S+\Delta B_E$ stays above $\Delta E_S$ throughout. Since $\rho_E$ also acquires coherence in the eigenbasis of $H_E$, it is no longer a Gibbs state, $\dd F_E^{\Cfrm}\neq0$, and $\Delta W_S^{\Cfrm}$ departs from the work cost $W$. 
The time integral of the right-hand side of \cref{eq:proposition1} (circles) follows $\Delta W_S^{\Cfrm}$ along the entire trajectory, which verifies \cref{lem:CA-work} in a case where framework C differs from the work cost. 
Frameworks B and C disagree in sign in the shaded regions, where $\Delta E_S$ is small.
There, the heat $\Delta Q_S^{\Bfrm}$ assigned by framework B is small but exceeds $\Delta E_S$, so $\Delta W_S^{\Bfrm}=\Delta E_S-\Delta Q_S^{\Bfrm}<0$ and $S$ performs net work. 
In framework C, instead, the increase of $B_E$ outweighs $\Delta E_S$, so that $\Delta W_S^{\Cfrm}=\Delta E_S+\Delta B_E>0$ and work has been done on $S$.

To summarize, we have derived exact relations among three definitions of work and discussed how each splits the energy change of the system into work and heat. 
Writing the difference between frameworks A and B through the interaction $H_{SE}$ generalizes the known relation and shows that their distinction blurs once the system and the environment become correlated. 
Framework C, built on information conservation, departs further from the other two. Its work differs from theirs by the expectation value of a commutator involving $H_{SE}$, the system Hamiltonian, and the entropy operator of the environment acting as an effective Hamiltonian. This relation extends to a time-dependent $H_E$ with one additional term.
Finally, we have illustrated our results for two qubits with an antiferromagnetic XY coupling, for which the work definitions differ in magnitude and, over finite time intervals, disagree on whether the system performs or receives work.\\

\begin{acknowledgments}
    The author thanks Michele Campisi for his lectures on quantum thermodynamics at the University of Pisa, and the Quantum Information Group at Scuola Normale Superiore di Pisa for providing a stimulating environment in which many of these ideas matured.
    Large language models were used to assist with mathematical brainstorming, scripting, and \LaTeX{} editing. The author takes full responsibility for the content of this work.
\end{acknowledgments}

\section*{End Matter}

Let us first derive \cref{eq:ep-evolution}. Differentiating $\langle r_j|r_k\rangle=\delta_{jk}$ gives $a_k\coloneqq\langle r_k|\dd r_k\rangle=-\langle\dd r_k|r_k\rangle$ and $\sum_k(|\dd r_k\rangle\langle r_k|+|r_k\rangle\langle\dd r_k|)=0$, so that the operator $\dd G_S=i\sum_k(|\dd r_k\rangle\langle r_k|-a_kP_k)$ is Hermitian. Since $\dd G_S|r_k\rangle=i(|\dd r_k\rangle-a_k|r_k\rangle)$, one finds $-i[\dd G_S,P_k]=|\dd r_k\rangle\langle r_k|+|r_k\rangle\langle\dd r_k|-(a_k+a_k^*)P_k=\dd P_k$, since $a_k$ is purely imaginary, and multiplying by $r_k$ and summing over $k$ gives $\dbar\rho_S^{(\mathrm{ep})}=\sum_kr_k\dd P_k=-i[\dd G_S,\rho_S]$.
Note that $\dd P_k=-i[\dd G_S,P_k]$ shows that the eigenprojectors of $\rho_S$ can only rotate. The change $\dd\rho_S$ therefore splits into a change of the spectrum and a rotation of the eigenprojectors. The same holds for any normal operator, as we use below for a time-dependent environment Hamiltonian $H_E(t)$.

To find $\dd G_S$ explicitly, we compare the matrix elements of $\dd\rho_S=\sum_k(\dd r_kP_k+r_k\dd P_k)$ in the eigenbasis of $\rho_S$ with those of the reduced dynamics $\dd\rho_S=-i[H_S,\rho_S]\dd t-i\tr_E[H_{SE},\rho_{SE}]\dd t$, using $\langle r_j|[H_S,\rho_S]|r_k\rangle=(r_k-r_j)\langle r_j|H_S|r_k\rangle$. The diagonal elements are $\langle r_k|\dd\rho_S|r_k\rangle=\dd r_k$, and since those of $[H_S,\rho_S]$ vanish, $\dd r_k=-i\,\dd t\,\langle r_k|\tr_E[H_{SE},\rho_{SE}]|r_k\rangle$, so that $\dbar\rho_S^{(\mathrm{ev})}=\sum_k\dd r_kP_k=-i\,\dd t\sum_kP_k\tr_E[H_{SE},\rho_{SE}]P_k$. The off-diagonal elements, $j\neq k$, are $\langle r_j|\dd\rho_S|r_k\rangle=(r_k-r_j)\langle r_j|\dd r_k\rangle=-i(r_k-r_j)\langle r_j|\dd G_S|r_k\rangle$, which for distinct eigenvalues gives
\begin{align}
&\langle r_j|\dd G_S|r_k\rangle=\langle r_j|H_S|r_k\rangle\dd t
+\frac{\langle r_j|\tr_E[H_{SE},\rho_{SE}]|r_k\rangle}{r_k-r_j}\dd t.
    \label{eq:off_diag_gs}
\end{align}
Since $\dd G_S =i\sum_k(|\dd r_k\rangle\langle r_k|-a_kP_k)$ has vanishing diagonal elements, using \cref{eq:off_diag_gs} we can write 
\begin{subequations}
\begin{align}
&\dd G_S=(H_S+V_S)\dd t -\sum_k\langle r_k|H_S|r_k\rangle\dd t\,P_k+\dd O_S,\\
&V_S\coloneqq\sum_{j\neq k}\frac{P_j\tr_E[H_{SE},\rho_{SE}]P_k}{r_k-r_j},
\end{align}
\end{subequations}
and choosing $\dd O_S=\sum_k\langle r_k|H_S|r_k\rangle\dd t\,P_k$, which commutes with all $P_k$, gives \cref{eq:ep-generator}.

We now prove \cref{lem:CA-work}. By \cref{eq:work-comparison}, it suffices to express the heat $\delta Q_S^{\Afrm}$ flowing into $S$ in framework A and the term $T_E\dd S_E$ through the interaction $H_{SE}$.
While the former is given by \cref{eq:A-heat-interaction}, for the latter we need the entropy differential of $\rho_E$, which we obtain here without diagonalizing the state. For a full-rank state $\rho$ and a function $f$ differentiable on its spectrum, $\dd\tr f(\rho)=\tr[f'(\rho)\dd\rho]$, even if $[\rho,\dd\rho]\neq0$. For $f(x)=x^n$, the product rule gives $\dd(\rho^n)=\sum_{m=0}^{n-1}\rho^m\dd\rho\,\rho^{n-1-m}$, so that, by the cyclicity of the trace, $\dd\tr[\rho^n]=\tr[n \rho^{n-1}\dd\rho]$. The identity then holds for polynomials by linearity, wherever the function $f$ can be approximated by a polynomial.
Since $f(x)=-x\ln x$ gives ${f'(x) = -\ln x -1}$, we have
\begin{align}
&\dd S=-\tr[(\ln\rho+\Id)\dd\rho]=-\tr[\dd\rho\ln\rho],
\label{eq:entropy-rate}
\end{align}
where the last equality uses $\tr\dd\rho=0$.

We apply \cref{eq:entropy-rate} to the environment, whose reduced state evolves as
\begin{align}
&\dd\rho_E=-i[H_E,\rho_E]\dd t-i\tr_S[H_{SE},\rho_{SE}]\dd t.
\end{align}
The local term does not contribute, since $\tr_E\big[[H_E,\rho_E]\ln\rho_E\big]=\tr_E\big[H_E[\rho_E,\ln\rho_E]\big]=0$, so that
\begin{align}
&\dd S_E=i\,\dd t\,\tr_{SE}\!\left[(\Id_S\otimes\ln\rho_E)[H_{SE},\rho_{SE}]\right].
\label{eq:sE}
\end{align}
Inserting \cref{eq:A-heat-interaction,eq:sE} into \cref{eq:work-comparison} gives
\begin{align}
&\dd W_S^{\Cfrm}=\delta W_S^{\Afrm}-i\,\dd t\,\tr_{SE}\!\left[\rho_{SE}[H_S\otimes\Id_E,H_{SE}]\right]\nonumber\\
&+iT_E\,\dd t\,\tr_{SE}\!\left[(\Id_S\otimes\ln\rho_E)[H_{SE},\rho_{SE}]\right]\nonumber\\
&=\delta W_S^{\Afrm}-i\,\dd t\,\langle[K_{SE},H_{SE}]\rangle_{SE},
\label{eq:proof-main}
\end{align}
where in the last step the second term was written as a commutator using the cyclicity of the trace. This proves \cref{lem:CA-work}.

Both the free energy of the environment and the extension of \cref{lem:CA-work} to a time-dependent $H_E$ rely on the differential of the bound energy $B_E=\tr_E[H_E\gamma_E]$, with $\gamma_E=e^{-\beta_EH_E}/Z_E$ and $S(\gamma_E)=S_E$ at each instant. Since $H_E=-T_E(\ln\gamma_E+\ln Z_E)$ and $\tr_E\dd\gamma_E=0$, \cref{eq:entropy-rate} applied to $\gamma_E$ gives $\tr_E[H_E\dd\gamma_E]=-T_E\tr_E[\dd\gamma_E\ln\gamma_E]=T_E\dd S_E$, so that
\begin{align}
&\dd B_E=T_E\dd S_E+\tr_E[\gamma_E\dd H_E].
\label{eq:dBE}
\end{align}
For fixed $H_E$, the last term vanishes, and the differential of the free energy $F_E^{\Cfrm}=E_E-B_E$, used in the discussion following \cref{lem:CA-work}, is
\begin{align}
&\dd F_E^{\Cfrm}(\rho_E)=\tr_E[H_E\,\dd\rho_E]-T_E\dd S_E\nonumber\\
&=T_E\tr_E\!\left[\dd\rho_E(\ln\rho_E-\ln\gamma_E)\right].
\label{eq:dfE}
\end{align}

For a time-dependent $H_E$, the first law of framework A, \cref{eq:A-first-law}, involves only $S$, and \cref{eq:sE} still holds, since the local term $-i[H_E(t),\rho_E]\dd t$ in $\dd\rho_E$ is a unitary rotation that does not change $S_E$. Inserting \cref{eq:dBE} into $\dd W_S^{\Cfrm}=\dd[E_S+B_E]$ and proceeding as in \cref{eq:proof-main} gives \cref{eq:proposition1-HE}. 
Besides the case of fixed $H_E$, the extra term vanishes when $H_E$ rotates with a fixed spectrum, $H_E(t)=U(t)H_E(0)U^\dagger(t)$. Using $U\dd U^\dagger=-\dd U\,U^\dagger$,
\begin{subequations}
\begin{align}
&\dd H_E=\dd U\,H_E(0)U^\dagger+UH_E(0)\,\dd U^\dagger=[\dd\Omega_E,H_E],\\
&  \dd\Omega_E\coloneqq\dd U\,U^\dagger,
\end{align}
\end{subequations}
and by cyclicity of the trace
\begin{align}
&\tr_E[\gamma_E\dd H_E]=\tr_E\big[\gamma_E[\dd\Omega_E,H_E]\big]\nonumber\\
& =\tr_E\big[\dd\Omega_E[H_E,\gamma_E]\big]=0,
\end{align}
since $\gamma_E$ is a function of $H_E$ and commutes with it. Physically, $B_E$ depends only on the entropy and on the spectrum of $H_E$, and a rotation leaves the spectrum unchanged.

For the two-qubits example, the reduced system state $\rho_S=(\Id_S+\bm r_S\cdot\bm\sigma)/2$, with $\hat{\bm n}\coloneqq\bm r_S/|\bm r_S|$, has eigenvalues $r_\pm=(1\pm|\bm r_S|)/2$ and eigenprojectors $P_\pm=(\Id_S\pm\hat{\bm n}\cdot\bm\sigma)/2$, so that the spectrum depends only on the length of $\bm r_S$ and the eigenbasis only on its direction. With $\dd r_\pm=\pm\dd|\bm r_S|/2$ and $\tr_S[H_SP_\pm]=\pm B\cos\theta$, \cref{eq:B-defs} gives $\dbar Q_S^{\Bfrm}=B\cos\theta\,\dd|\bm r_S|$. Since $H_S$ is fixed and $\sum_kr_k\dd P_k=|\bm r_S|\,\dd\hat{\bm n}\cdot\bm\sigma/2$, it also gives $\dbar W_S^{\Bfrm}=B|\bm r_S|\,\dd\cos\theta$. 

The entropy of a qubit depends only on the length of its Bloch vector, $S=h(|\bm r|)$ with $h(x)=-\sum_\pm\frac{1\pm x}{2}\ln\frac{1\pm x}{2}$ decreasing in $x$, so the states with entropy $S_E$ are those with $|\bm r|=|\bm r_E|$. Minimizing their energy $B\,r_z$ gives the completely passive state with Bloch vector $(0,0,-|\bm r_E|)$ and $B_E=-B|\bm r_E|$, which yields \cref{eq:qubit-C} through $\dd W_S^{\Cfrm}=\dd[E_S+B_E]$. Since the Gibbs state $e^{-\beta B\tau_z}/Z$ has Bloch vector $(0,0,-\tanh\beta B)$, the intrinsic temperature of $E$, which enters $K_{SE}$, follows from $\tanh(\beta_EB)=|\bm r_E|$.

The curves in \cref{fig:works} were obtained by exact diagonalization of $H_{\rm tot}$, with the rates $\dbar W_S^{\Bfrm}/\dd t$, $\dd W_S^{\Cfrm}/\dd t$, and the right-hand side of \cref{eq:proposition1} evaluated on a grid of $6001$ points in $0\leq Bt\leq2\pi$. Along the trajectory, $|\bm r_S|>0.6$ and $0<|\bm r_E|<1$, so the eigenvectors of $\rho_S$ are well defined and smooth, and $\rho_E$ is full rank with finite $T_E$. The eigenvalue differentials in $\dbar Q_S^{\Bfrm}$ are computed as $\dd r_k=\langle r_k|\dd\rho_S|r_k\rangle$, and $\Delta W_S^{\Cfrm}=\Delta[E_S+B_E(\rho_E)]$ is evaluated directly from the state at each time, so it provides a reference independent of the time integration used for the circles. The right-hand side of \cref{eq:proposition1} agrees with $\dd W_S^{\Cfrm}$ to machine precision at every grid point, and its time integral, obtained with the trapezoidal rule, reproduces $\Delta W_S^{\Cfrm}$ to within $10^{-6}B$.


\begin{thebibliography}{9}
\bibitem{Alicki} R. Alicki, \href{https://doi.org/10.1088/0305-4470/12/5/007}{J. Phys. A: Math. Gen. \textbf{12}, L103 (1979)}.
\bibitem{Binder} F. C. Binder, S. Vinjanampathy, K. Modi, and J. Goold, \href{https://doi.org/10.1103/PhysRevE.91.032119}{Phys. Rev. E \textbf{91}, 032119 (2015)}.
\bibitem{Campbell} S. Campbell \textit{et al.}, \href{https://doi.org/10.1088/2058-9565/ae1e27}{Quantum Sci. Technol. \textbf{11}, 012501 (2026)}.
\bibitem{Chenu} S. Alipour, A. T. Rezakhani, A. Chenu, A. del Campo, and T. Ala-Nissila, \href{https://doi.org/10.1103/PhysRevA.105.L040201}{Phys. Rev. A \textbf{105}, L040201 (2022)}.
\bibitem{Bera} M. N. Bera, A. Riera, M. Lewenstein, Z. Baghali Khanian, and A. Winter, \href{https://doi.org/10.22331/q-2019-02-14-121}{Quantum \textbf{3}, 121 (2019)}.
\bibitem{Ahmadi} B. Ahmadi, S. Salimi, and A. S. Khorashad, \href{https://doi.org/10.1038/s41598-022-27156-0}{Sci. Rep. \textbf{13}, 160 (2023)}.
\bibitem{Hewgill} A. Hewgill, A. Ferraro, and G. De Chiara, \href{https://doi.org/10.1103/PhysRevA.98.042102}{Phys. Rev. A \textbf{98}, 042102 (2018)}.
\bibitem{BeraNC} M. N. Bera, A. Riera, M. Lewenstein, and A. Winter, \href{https://doi.org/10.1038/s41467-017-02370-x}{Nat. Commun. \textbf{8}, 2180 (2017)}.
\bibitem{NielsenChuang} M. A. Nielsen and I. L. Chuang, \href{https://doi.org/10.1017/CBO9780511976667}{\textit{Quantum Computation and Quantum Information}, 10th anniversary ed. (Cambridge University Press, Cambridge, 2010)}.
\end{thebibliography}
\end{document}